%% file: paper.tex
\documentclass{egpubl}
\usepackage{eurovis2027}

\preprint   

\CGFccby

\usepackage[T1]{fontenc}
\usepackage{dfadobe}  

\usepackage{cite}  
\BibtexOrBiblatex
\electronicVersion
\PrintedOrElectronic
\ifpdf \usepackage[pdftex]{graphicx} \pdfcompresslevel=9
\else \usepackage[dvips]{graphicx} \fi
\usepackage[caption=false]{subfig}

\usepackage{egweblnk}

\title[Application Papers in the Age of AI]%
      {Application Papers in the Age of AI:\\ Towards Greater Impact in the Domain Sciences}

\usepackage{xspace}
\usepackage{array}
\usepackage{tabularx}
\newcommand{\ac}{AppCard\xspace}
\newcommand{\acs}{AppCards\xspace}
\author[Miao et al.]
{\parbox{\textwidth}{\centering Haichao Miao$^{1}$\orcid{0000-0001-6580-2918}
        and Shusen Liu$^{1}$\orcid{0000-0002-6455-8391} and Peer-Timo
        Bremer$^{1,2}$\orcid{0000-0003-4107-3831} }
        \\
{\parbox{\textwidth}{\centering $^1$ Center for Applied Scientific
    Computing (CASC), Lawrence Livermore National Laboratory \\
        $^2$ Center for Extreme Data Management Analysis and
        Visualization (CEDMAV), University of Utah
       }
}
}

\usepackage{xcolor} 

\begin{document}

\maketitle
\begin{abstract}
According to the VIS website "\emph{Application papers underline the impact and importance of data visualization research, demonstrating its relevance beyond the VIS research community.}" 
However, between learning about the domain problem, implementing bespoke solutions, and preparing the manuscript, traditional application papers are also some of the most labor intensive submissions.
Yet their reach in the application domain at least according to their citations remains limited. 
In this position paper, we argue for rethinking the ultimate purpose (impact in science) and value
proposition of application research in visualization.
As a potential solution, we propose \emph{Application Cards (AppCards)}, an alternative structure. 
\acs consist of a \emph{Human-Focused Summary} and an \emph{Agent-Ready Specification} describing the application and its reusable knowledge.
The Human-Focused Summary outlines the domain problem, design rationale, chosen solution, and limitations.
The Agent-Ready Specification provides structured requirements, assumptions, dependencies, failed alternatives, and verification procedures to support reproducibility and adaptation.
We envision both documents to be reviewed, published, and cited as part of the academic ecosystem and hosted on platforms such as HuggingFace or a community-maintained AppCard Hub. These platforms would support discovery and adaptation while providing ongoing indicators of utility through usage, reuse, and community engagement, rather than requiring a confirmatory user study of a fixed interface.
We argue that in the age of AI assisted development and writing, \acs could increase the number of solutions developed, their downstream impact, and ultimately re-focus the human effort on advancing science rather than documenting an increasingly outdated process. 
As an illustration of this proposal, we present an \ac for a project focused on visual analysis for photogrammetric inspection of cylindrical coil assemblies, whose deployment is being pursued with domain experts.
Given the same coil dataset, Astra~6 reproduced the original tool's inspection workflow far more faithfully from the Agent-Ready Specification alone than from the application paper alone.
\end{abstract}  

\input{intro}

\input{related}

\input{position}

\input{case_study}

\input{discussion_conclusion}

\bibliographystyle{eg-alpha-doi}
\bibliography{references}

\end{document}

%% file: intro.tex
\section{Introduction}

Over the past several decades, the visualization and data analysis community has developed an enormous number of tools and techniques. Each is typically documented with compelling examples of a particular application or a novel capability, and collectively they span nearly every data type, analysis task, and scientific domain one might imagine. Nevertheless, the overall impact of this body of work on everyday scientific practices remains far smaller than its breadth would suggest. Even cursory discussions with scientists across domains routinely reveal obstacles that, at least conceptually, could be addressed through the clever application or minor modification of existing approaches. Yet, at least anecdotally, most of these challenges either remain open or are ultimately addressed by bespoke solutions developed within the application domain, often by reinventing aspects of otherwise well-known techniques.

The difficulty is that many real-world obstacles are just unique enough to prevent standard approaches from applying directly. Recognizing which existing tools are relevant and how they might be assembled into a solution requires the expertise of a visualization researcher, expertise that is frequently not available to the domain scientists who face the problem. Furthermore, once data curation, custom interfaces, and the inevitable modifications to existing techniques are taken into account, even a conceptually simple application has traditionally required months of dedicated development effort. Ideally, the visualization researcher involved then writes an application paper that defends the choice of techniques and the resulting design, and that demonstrates some notion of general utility through a user study or other form of evaluation. Such a publication serves two purposes. First, it contributes to some application domain and records the underlying ideas so that others may use and extend them. Second, it provides academic credit, which remains essential for hiring, promotion, and tenure. 

There is reason to believe that neither purpose is being served well. 
One indicator are citations: Of the 18 best papers at IEEE VIS between 2000-2025 labeled as "application" (either in the award category or as their paper type) on average 75\% of their citations are from the visualization (50\%) or other CS communities graphics, HCI, ML, etc. (25\%) while only 16\% are from other sciences and 9\% from engineering fields. 
While this is far from a rigorous citation analysis, one may have hoped for a reverse distribution as many application domains have vastly larger communities and thus potential for uptake. 
Within the visualization community itself, the picture is similar. 
In the same small sample, the median citation count of papers awarded the application best paper designation at IEEE VIS between 2003 and 2008, the period during which this designation existed explicitly, is 42, whereas the median for SciVis best papers over the same period is 104. 
Overall, the above matches the common impressions that current application papers are some of the most labor intensive to produce, yet least rewarded according to prevailing academic standards and still do not have the desired broad impact. 

As the first multimodal large language models (LLMs) emerged, AVA~\cite{liu2024ava} proposed a new kind of autonomous visualization agent that uses these models to inspect its own rendered output and iteratively refine visualizations in response to natural-language goals.
ParaView-MCP~\cite{liu2025paraview} brought that feedback loop to ParaView, giving agents direct control over its visualization pipelines through the Model Context Protocol.
Agentic coding tools have made the development of solutions dramatically faster, to the point where full-fledged visual analytics systems can be built in days or even hours. 
Similarly, setting aside current guidelines on ethical publishing, a traditional long-form paper can now be produced quickly and with limited human intervention. 
Neither the software nor the manuscript is therefore remarkable in and of itself.
Researchers in other fields have likewise begun to question whether the traditional paper remains the right format for sharing scientific insights in the age of AI~\cite{miao2026reimagining,lu2026agentic}.
Furthermore, the paper represents a static snapshot that serves a number of different purposes, explaining the domain problem and the solution, providing technical details to allow reproduction, and ideally containing a high level description of the software.
These goals are not necessarily aligned and especially with limited space can lead to conflicting objectives, i.e., making the concepts easy to understand and adapt to another domain may require very different information than making the solution replicable by another visualization researcher. 
Compressing the research process into a linear narrative also incurs a ``storytelling tax,'' discarding failed experiments, rejected hypotheses, and exploratory branches~\cite{liu2026last}.

Despite these new developments, the core challenge, and therefore the core intellectual contribution, of application-focused research remains unchanged: connecting with domain experts to understand their needs, recognizing a viable path toward a solution, and making that knowledge available for others to use and adapt.
As an tentitive step toward addressing the challegnes visualizaiton application paper face in the age of AI, we propose Application Cards (\acs) to help visualization researchers and domain scientists develop and adapt more solutions, and to give researchers credit for that work (Figure~\ref{fig:overview}).
\acs communicate this knowledge through two complementary documents: First, a Human-Focused Summary describes the domain problem, the design rationale, and the solution, including potential shortcomings and alternatives.
Second, an Agent-Ready Specification, typically in the form of structured text, includes the information necessary for another coding agent to reproduce the solution and extend it readily to similar use cases in the same or other domains.
We envision these documents hosted on platforms such as Hugging Face, the Genesis Mission, or a community-maintained AppCard Hub. Such platforms would provide ongoing indicators of utility through usage counts, adaptations, and community endorsements, analogous to the role of repository activity on GitHub. This shifts the assessment of utility from a confirmatory study of one interface at publication to the contribution's uptake and reuse over time.

Our case study compares the inspection workflows that two coding agents recovered from an \ac and a traditional application paper on photogrammetric inspection of cylindrical coil assemblies (Section~\ref{sec:case_study}) that the author team is currently working on. The supplementary material includes both the \ac and the paper, which a multi-agent system drafted with limited human input.
Although the manuscript is not ready for submission, the project's success and path toward deployment and adoption by domain experts suggest that, with further user input and revision, it could become a paper with a good chance of acceptance at a major visualization venue.
In this position paper, we argue for rethinking how application research in visualization is reviewed, published, and credited, and present \acs as a concrete alternative to the traditional long-form paper.

%% file: related.tex
\section{Related Work}
\label{sec:related}

Efforts beyond the visualization community are already rethinking how research contributions are documented, shared, and reused by people and agents.
We situate \acs in this broader context and revisit the intended role of visualization application papers: to explain how visualization addresses domain problems, justify design choices, and demonstrate benefit in practice.

\subsection{Application Contributions in Visualization}
Application contributions in visualization are problem-driven, and the
design study is their most developed methodological form. Munzner's paper
types~\cite{munzner_process_2008} describe a design study paper as making the
case that a visual representation suits a particular domain problem; its
contribution is ``not typically a new algorithm or technique, but rather a
well-reasoned justification of how existing techniques can be usefully
combined,'' and adoption by the target users is valuable evidence. Sedlmair
et al.~\cite{sedlmair_design_2012} define a design study as a project in which
visualization researchers analyze a specific real-world problem faced by
domain experts, design a visualization system that supports solving it,
validate the design, and reflect on lessons learned to refine visualization
design guidelines; they treat collaboration with domain experts as mandatory.
Regarding contributions, they argue that the problem
characterization and abstraction is first-class, because later researchers
can build on it. 
Meyer and Dykes~\cite{meyer_criteria_2020} call for transparent reporting of context,
design decisions, and evidence so that readers can judge transferability,
and state that a design study is not reproducible, nor should it be.

Evaluation research describes how such work demonstrates benefit.
Lam et al.~\cite{lam_empirical_2012} include evaluating visual data analysis
and reasoning, whether a tool helps domain users generate actionable
knowledge, among seven scenarios, but found such process-oriented
evaluations in only about 15\% of surveyed papers. Shneiderman and
Plaisant~\cite{shneiderman_strategies_2006} assess tools through long-term
case studies of expert users pursuing their professional goals.
AppCards drop the requirement for confirmatory usability studies whose main purpose is to show that one fixed interface works; Munzner already suggested that formative rather than summative studies fit design studies better~\cite{munzner_process_2008}.

\subsection{Research When Building and Writing Are Cheap}
Recent position papers in visualization examine how coding agents change
research. Vink et al.~\cite{vink2026position} argue that effort shifts from
implementation to problem formulation and evaluation, and describe
specification-driven generation from structured requirements on tasks, data
abstractions, and interactions. Merino et al.~\cite{merino2026towards}
observe that human judgment becomes the scarce resource and call for
incentives that reward documented, maintained tools. Ruan
et al.~\cite{ruan2026qualitative} show that LLMs already assist across the
stages of the design-study process. Neighboring HCI research reaches similar conclusions.
Adar et al.~\cite{adar2026revibing} rebuilt ten UIST systems from their papers
alone with coding agents.
Hartmann~\cite{hartmann2026systems} urges systems research to explore
families of prototypes and learn from deployments, warning that evaluation
may become the new bottleneck, and Bernstein~\cite{bernstein2026interface}
envisions interfaces generated on demand for each user. Writing is becoming
cheap as well: Agents4Science, a 2025 conference that required an AI agent
as first author and used AI reviewers, accepted 48 papers, although
submissions written entirely by AI were accepted at a lower rate than those
with human input~\cite{bianchi2025exploring}.

These works agree that the scarce contribution is shifting from building
systems toward understanding problems and evaluating outcomes, but they
retain the paper as the unit of contribution; Vink et al.~\cite{vink2026position} conclude that AI
reinforces rather than disrupts the foundations of visual analytics. 
To our knowledge, AppCards are the first proposal in
visualization to replace the application paper, for contributions that
connect a domain need to a solution built mainly from existing techniques,
with a publication format designed for both people and agents.

\subsection{Research Artifacts for People and Agents}
Model Cards~\cite{mitchell_modelcards_2019} and
Datasheets~\cite{gebru_datasheets_2021} document intended use and limitations
so that readers can judge whether an artifact suits their context.
Executable documents keep a paper's text, code, and data in one source from
which its results can be regenerated: Gentleman et al.~\cite{gentleman_statistical_2007} bundle these
into a single package for statistical analyses,
and Living Papers~\cite{heer2023living} compile one article into print,
interactive, and machine-readable versions. These formats supplement a paper.

\begin{table}[t]
  \centering
  \footnotesize
  \caption{AppCards compared with related formats for documenting research.
    \emph{Paper}: relation to the traditional paper (-- if the work is not a
    publication format). \emph{Reader}: intended consumer. \emph{Goal}: what
    the reader does with the work.}
  \label{tab:formats}
  \setlength{\tabcolsep}{4pt}
  \begin{tabularx}{\columnwidth}{@{}>{\raggedright\arraybackslash}Xlll@{}}
    \hline
    Format & Paper & Reader & Goal \\
    \hline
    Model Cards~\cite{mitchell_modelcards_2019},\newline
      Datasheets~\cite{gebru_datasheets_2021} & supplements & human & select \\
    Executable Documents\newline
      \cite{gentleman_statistical_2007,heer2023living} & supplements & human & reproduce \\
    Agentic Dashboards~\cite{lee2026agentic} & -- & agent & re-run \\
    Paper2Agent~\cite{miao2026reimagining} & derived & agent & reproduce \\
    Agent-Native Artifacts~\cite{liu2026last} & replaces & both & reproduce \\
    Agentic Publ.\ Protocol~\cite{lu2026agentic} & keeps & both & reproduce \\
    Blueprints~\cite{ma2026epistemic} & supplements & reviewer & verify \\
    \hline
    \textbf{AppCards} & \textbf{replaces} & \textbf{both} & \textbf{adapt} \\
    \hline
  \end{tabularx}
\end{table}

Recent proposals address agents directly (Table~\ref{tab:formats}). Within
visualization, Lee et al.~\cite{lee2026agentic} translate their published
visual analytics application into stage-wise specifications that a coding
agent follows, as part of a runtime design paradigm rather than a publication
format. Paper2Agent~\cite{miao2026reimagining} turns a paper and its code into
a tested agent that reproduces its analyses and results. Agent-Native Research
Artifacts~\cite{liu2026last} replace the narrative paper with a layered
package of logic, code, exploration history, and evidence. The Agentic
Publication Protocol~\cite{lu2026agentic} publishes a versioned repository
in which instructions for agents accompany the manuscript, but the
manuscript remains the primary record of the work. Ma~\cite{ma2026epistemic}
proposes blueprints that link claims to evidence to make papers cheaper to
verify.

These efforts measure success by an agent reproducing or verifying a paper's
computational claims.
The domain understanding and abstraction central to a visualization application are not reproducible in this computational sense~\cite{meyer_criteria_2020}.
SWE-agent~\cite{yang_sweagent_2024} supports a dedicated Agent-Ready Specification,
performing substantially better with an interface designed for agents than
with one designed for humans. Adar et al.~\cite{adar2026revibing} suggest that
authors supply specifications and tests for reimplementation.

\subsection{Verification, Credit, and Dissemination}
Executable tests, as in SWE-bench~\cite{jimenez_swebench_2024}, show that an
implementation satisfies the behaviors they encode, although test suites can
be incomplete; evidence that a solution improves a scientific workflow must
come from its use. Computing venues already review artifacts alongside
papers. ACM's badges distinguish artifacts that are available, functional,
and reusable, the last meaning documented well enough for others to
repurpose~\cite{acm_artifacts_2026}. The Graphics Replicability Stamp
certifies that the results of TVCG and CGF papers can be reproduced, yet as
of 2020 few visualization papers carried it~\cite{fekete_reproducibility_2020}.
Fekete and Freire add that applications and design studies cannot be
reproduced, only replicated in the context of the tasks they were designed
to support, which is the kind of reuse the Agent-Ready Specification targets.

The Journal of Open Source Software publishes short, citable articles backed
by reviewed software~\cite{smith_joss_2018} and in 2026 revised its criteria
toward research impact and design decisions, noting that the marginal cost of
generating code is approaching zero~\cite{smith_joss_2026}.
Software citation principles~\cite{smith_citation_2016} and the FAIR and FAIR4RS principles~\cite{wilkinson_fair_2016,barker_fair4rs_2022} guide how documents and the artifacts they reference, including an archived reference implementation, can be identified, credited, and reused by people and agents.
Infrastructure such as the U.S.\ Genesis Mission~\cite{doe_genesis_2025,whitehouse_genesis_2025} or community platforms such as Hugging Face could host AppCards.
How cards are reviewed, maintained, and credited remains open (Section~\ref{sec:discussion}).

%% file: position.tex
\begin{figure*}[t]
    \centering
    \includegraphics[width=\textwidth]{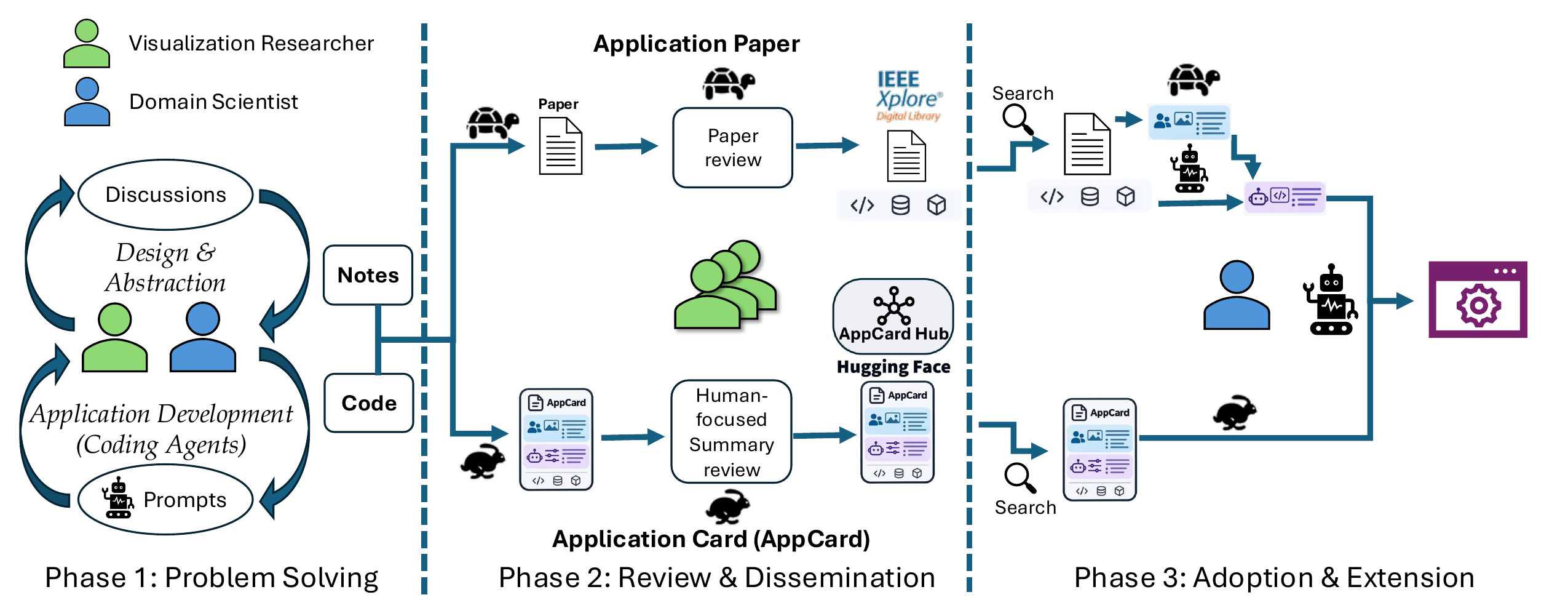}
    \caption{In Phase~1, domain scientists and visualization researchers define the problem together and refine a solution with coding agents, producing notes, prompts, and code.
    In Phase~2, the authors use these materials to write a traditional application paper (top) or prepare an Application Card (\ac, bottom).
    The paper presents the design and implementation as a narrative for peer review and archiving.
    The card pairs a Human-Focused Summary of the domain problem, design rationale, and alternatives with an Agent-Ready Specification of the requirements and checks for rebuilding the solution.
    Reviewers assess the design rationale in the summary, and the authors publish both documents together on a searchable platform.
    In Phase~3, a team that finds the paper must recover the requirements from the narrative and any available code.
    A team that finds the card can use the summary to judge whether the approach fits its problem, then give the specification to a coding agent to guide adaptation.
    The tortoises and hares mark the steps where we expect the card to save time.}
    \label{fig:overview}
\end{figure*}

\section{Rethinking Application Papers in Age of AI}
\label{sec:position}

We take the following position:
\begin{quote}\itshape
For application research in visualization, the long-form paper should no longer be the primary unit of publication.
Its core contribution, connecting a domain need to a reusable solution built mainly from existing techniques, should be reviewed, published, and credited directly, in a form designed for the people and the AI agents who will actually use it. The hosting platform should provide ongoing indicators of utility through usage, reuse, and community engagement after publication.
\end{quote}

For decades, a working system and a carefully evaluated manuscript signaled months of engagement with a domain. The effort of implementation and writing served as a proxy for the work of understanding the problem and designing a solution.
Agentic tools have broken this link.
In our case study, coding agents implemented the inspection software in about three days under a visualization researcher's guidance. A multi-agent system then drafted the manuscript with limited human input (Section~\ref{sec:case_study}).
Continuing to require them asks authors to spend scarce human effort on precisely the parts that machines now do well, and asks reviewers to judge contributions by proxies that no longer hold.

An application paper also serves poorly the goal that it exists for: reach into the targeted domain sciences.
Its knowledge is written for reviewers, frozen at publication, and phrased in the vocabulary of a single project.
Meanwhile, its most likely first reader is no longer a person but a research agent summarizing the literature for a domain scientist, followed by a coding agent attempting to rebuild the solution from prose and, at best, a code repository.
If an agent can write the paper and other agents are its first readers, the paper has become an intermediary format between machines, and the human contribution is diluted at every step.
Publishing the Human-Focused Summary directly allows domain scientists and visualization researchers to judge whether the problem was understood, the design is sound, and the approach suits their needs. The Agent-Ready Specification gives a coding agent the requirements for rebuilding the solution and adapting it to a new problem (Figure~\ref{fig:overview}).

\acs drop the requirement for long-form prose and for confirmatory user studies of a single fixed interface.
They require an explicit, domain-neutral abstraction grounded in work with domain experts and a documented design rationale that includes failed alternatives.

The Agent-Ready Specification provides a detailed problem description, explicit requirements, and verification procedures for checking a rebuilt or adapted implementation.
In this setting, the specific design or interface of a particular system becomes far less relevant, since it can be updated trivially through a few prompts to suit a new user or a new problem.

\acs thus encapsulate the same fundamental intellectual contribution as existing application papers, and we expect them to be significantly easier to replicate and adopt, and considerably faster both to develop and to review.
Finally, we recognize that publishing \acs instead of papers and potentially encouraging a drastic increase in the number of \acs produced, would have implications for peer review, for publication venues, and for current academic practices more broadly.
We welcome a wider discussion of how this ecosystem could adapt, and we hope that historical traditions will not be allowed to hamper future advances.

\subsection{Application Cards (AppCards)}
\label{sec:appcards}

\acs as described below are adapted specifically to the concept of a design study~\cite{munzner_nested_2009, sedlmair_design_2012} aimed at combining or adapting existing visualization and analysis techniques to a particular application domain.
This use case carries two important assumptions: First, the contribution centers on understanding a domain challenge and connecting it to a reusable solution; second, the techniques used are established enough not to require detailed peer review in their own right.
Review can then focus on the problem characterization, abstraction, and design rationale.
New algorithms or techniques still require peer review in their own right.
\acs almost directly encode the information used during the development of the solution, while the traditional paper is a prose summary of the domain concepts, the solution, and the implementation.
In the future, we expect a concept similar to \acs to be developed for technique papers as many of the challenges described above are also of concern.
However, it is unclear what content should be required for both human and agent audiences in that context and this discussion is beyond the scope of this paper.

\subsubsection{Human-Focused Summary}

In Munzner's nested model~\cite{munzner_nested_2009}, the Human-Focused Summary addresses the outer levels (domain characterization and data/task abstraction), together with the rationale connecting them to the chosen solution.
More concretely, it describes the domain challenge to the visualization audience focusing on the high level need and translates the domain concepts into the generic language and abstractions used by common tools.
In describing the solution, authors should explain which alternative designs they considered and why they discarded them.
The summary should also explain the intended use, the conditions under which the solution applies, and its known limitations. Authors must justify the connection between the domain need and the chosen design, but need not include a confirmatory user study or proof of scientific impact as a condition of publication.
Authors and users may add accounts of deployment or measured benefit as evidence becomes available.

The Human-Focused Summary will make it easier for domain scientists to recognize their problem and understand the path to a solution without being distracted or confused by implementation specific details.
As the supplementary example illustrates, the summary can use bulleted lists, tables, or other short forms.

\subsubsection{Agent-Ready Specification}

The Agent-Ready Specification expresses the inner levels of the nested model (encoding, interaction, and algorithms) as requirements and verification checks.
At the time of this writing, information for an Agent-Ready Specification is typically recorded in hierarchical markdown files though many other text based formats would work equally well.
The key change is a switch away from code to a more human readable (though not human focused) format.
The specific code and in fact the specifics of the interface design, layout, and even interaction patterns are less salient as changing them incurs almost no marginal cost.
The specification should record the rationale for the solution, the conditions for a valid result, and safeguards against common mistakes.
Furthermore, whenever feasible, the Agent-Ready Specification should include the history of the solution in terms of alternative paths or discarded ideas.

As demonstrated by the example in the next section, we find that the Agent-Ready Specification bears strong resemblance to project descriptions and grading rubrics that might be found in a class setting albeit targeted for agents and not students.
Common changes in file format, image sizes, binary encoding, etc. that would all require explicit changes to a codebase by a reasonably knowledgeable user are implicitly handled by the coding agent.
Higher level changes that may require additional data processing like an outlier detection, data smoothing, or slight variations in algorithms can be achieved in the future through additional requirements in a simple and transparent manner.
Finally, the verification and more importantly the pitfalls section provide guardrails against non-expert users adopting an ill-fitting approach to a future problem. 

\subsubsection{Living Documents and a Platform for AppCards}
We expect \acs to be discovered most often by a research agent searching on behalf of a domain scientist, as envisioned in Phase~3 of Figure~\ref{fig:overview}. A scientist describes a problem, and the agent searches for relevant solutions, identifies promising cards, and presents them for consideration before a coding agent adapts the chosen approach. A domain expert inspecting the inside of a pipe, for example, may benefit from a solution developed for cracks in coil potting without knowing that project's terminology or the visualization literature. Hosting platforms should therefore make cards accessible to automated search and retrieval, indexing the domain-neutral problem and task abstractions described above so that agents can find relevant work across application domains.

\begin{figure}[htb]
    \centering
    \includegraphics[width=0.64\columnwidth]{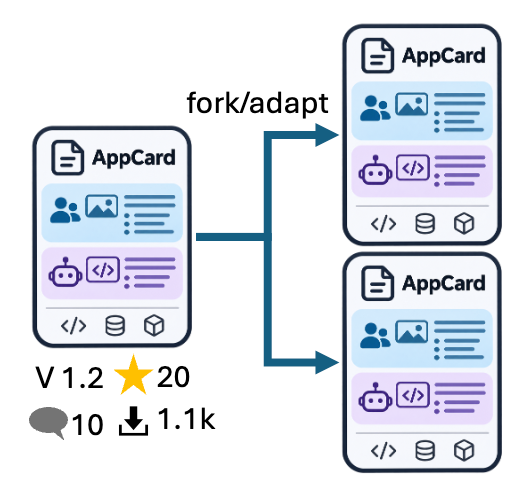}
    \caption{Illustration of a platform for AppCards showing how teams can reuse a published AppCard and share their adaptations. Downloads indicate the card's reach, stars signal interest, and comments let users describe where the card proved useful and what they changed.}
    \label{fig:appcard-hub}
\end{figure}

We suggest hosting \acs on Hugging Face, which already supports sharing and discussing Model Cards, or exploring a home within the U.S. Genesis Mission's scientific AI infrastructure~\cite{doe_genesis_2025}.
Ideally, the VIS community would establish and maintain an \emph{AppCard Hub} (Figure~\ref{fig:appcard-hub}) where people can discover, share, and extend \acs.
Such a platform should provide searchable access for people and agents, version history, discussion, links between related cards and their adaptations, and visible metrics of usage, reuse, and community engagement. Both documents should be versioned together, with stable identifiers for citation and preserved snapshots of reviewed releases. Code and data could accompany a card when available, while remaining optional.

These platform metrics would provide an ongoing assessment of practical utility, analogous to how repository activity informs judgments about software on GitHub. We use three general categories: usage, such as downloads or recorded launches where available; reuse, such as forks, derived cards, and linked adaptations; and community engagement, such as endorsements (stars or likes), discussions, and reports from users. Endorsements indicate interest, while linked adaptations and reports of use provide stronger evidence that others find the contribution useful. The platform should display these signals separately and over time so that people and agents can assess a card's uptake and continued use. They are indicators of utility and reach; claims about particular scientific outcomes still require evidence from the applications concerned.

A living card can accumulate corrections, reports of unsuccessful reuse, and requirements or verification checks learned from later applications.
Teams can fork a particular version of a card and adapt it to new problems while preserving the link to that version.
Authors and domain partners may add accounts of deployment and scientific outcomes as they emerge, providing context for the platform metrics (Section~\ref{sec:discussion}). Together, this feedback and the recorded lineage of adaptations make the card a growing resource for future work and provide a traceable record of reuse beyond citations. Preserving earlier releases allows this evolution while keeping the contribution that was reviewed and cited identifiable.

%% file: case_study.tex
\subsection{Case Study: Visual Analysis for Photogrammetric Inspection of Cylindrical Interiors}
\label{sec:case_study}

The project involved collaborating with metrologists to build a visual analysis tool for inspecting the interiors of cylindrical copper coil assemblies, with coding agents supporting implementation under human guidance.
We describe how the project's domain knowledge, design rationale, and technical requirements were captured in a Human-Focused Summary and an Agent-Ready Specification.
We then compare reproductions based on the Agent-Ready Specification and the application paper, using the original data to examine which aspects of the inspection workflow each recovered.

\subsubsection{Designing the Visual Inspection Tool}

In the existing workflow, a metrologist physically enters the bore with a flashlight and photographs cracks in the potting, chips, voids, and other defects by hand.
A close-up can show a crack in detail, but it rarely establishes where the crack lies on the repetitive surface.
In our discussions, the metrologist emphasized that the most important quantity was how many winding turns a crack crosses.
Inspectors therefore need to locate a defect in the context of the winding and still be able to return to the photograph that shows it.

\begin{figure*}[p]
    \centering
    \begin{minipage}{0.85\textwidth}
        \centering
        \subfloat[Original inspection tool developed with Codex using GPT 6 Astra and GPT 6.1 Sol.\label{fig:inspection-original}]{%
            \includegraphics[width=\linewidth]{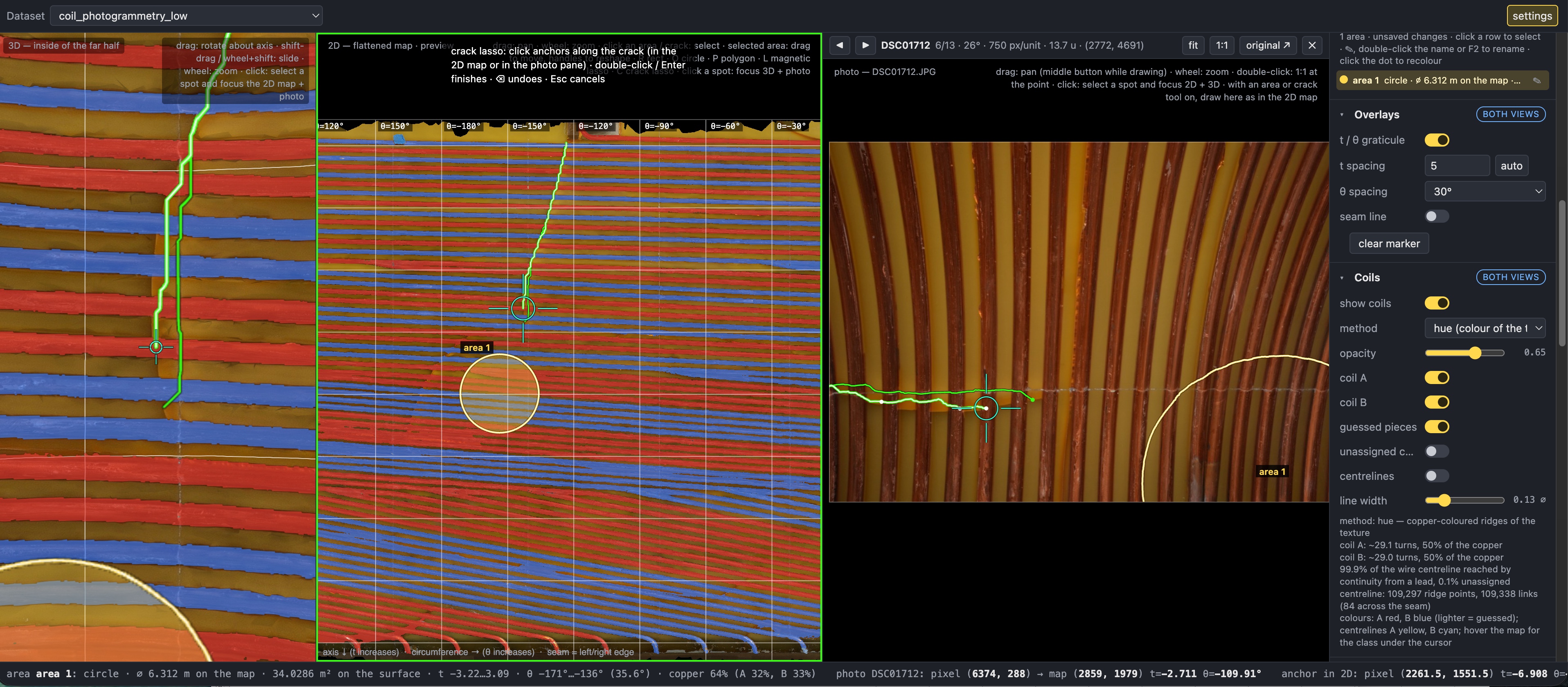}}
        \par
        \subfloat[Codex using GPT Astra~6 reproduction from the \ac.\label{fig:inspection-reconstructed}]{%
            \includegraphics[width=\linewidth]{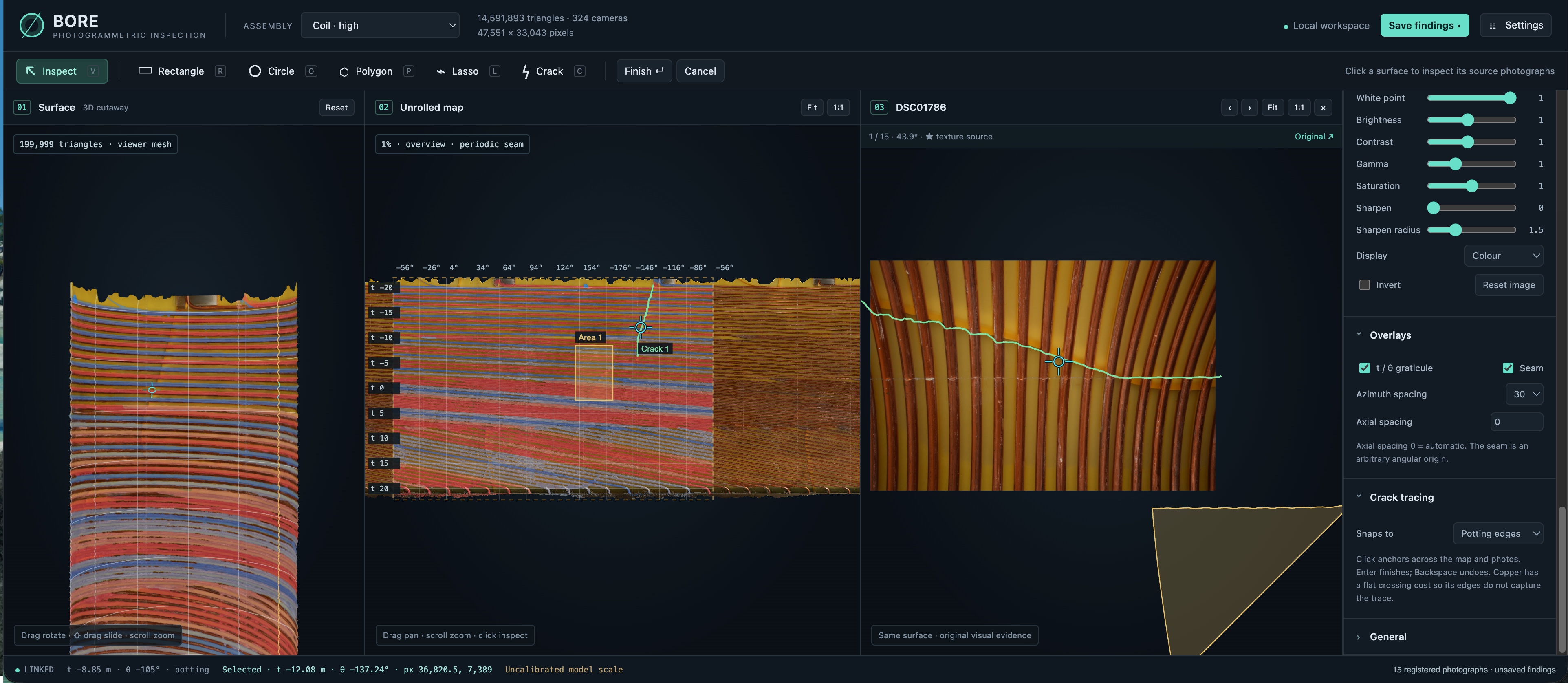}}
        \par
        \subfloat[Codex using GPT Astra~6 reproduction from the application paper.\label{fig:inspection-paper-reconstructed}]{%
            \includegraphics[width=\linewidth]{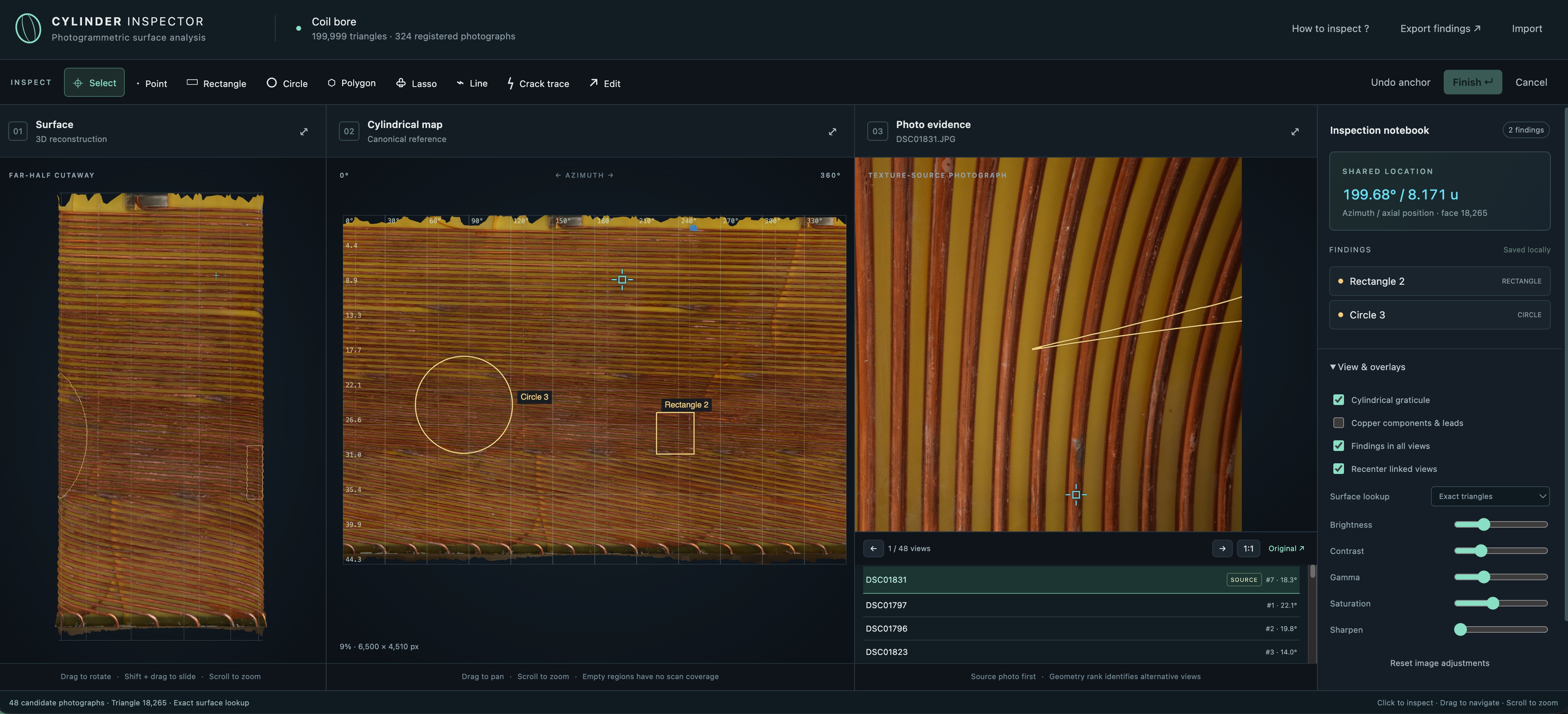}}
    \end{minipage}\hfill
    \begin{minipage}{0.13\textwidth}
        \raggedright
        \caption{The original inspection tool and both reproductions link a 3D cutaway, an unrolled cylindrical map, and source photographs. Despite this shared visual design, the reproductions differ in their inspection capabilities and interaction behavior (Table~\ref{tab:inspection-reproduction}).}
        \label{fig:inspection-comparison}
    \end{minipage}
\end{figure*}

The project combined visualization, photogrammetry, and metrology expertise.
In about two weeks, we helped build a rig that moves a high-resolution camera on linear and rotational stages through the bore, and used commercial photogrammetry software (Metashape) to reconstruct the photographed interior surface.
Even with the digital scan, it was difficult to survey the whole interior in 3D.
We therefore designed a visualization system that linked an unrolled map of the bore to a 3D cutaway and the registered source photographs (Figure~\ref{fig:inspection-original}).
With this visualization tool, an inspector can locate a crack on the map, examine the surface relief in 3D, and check the trace against a photograph.
A segmentation overlay shows how the trace crosses the winding.
Coding agents using a mix of Codex models (6 Astra and 6.1 Sol) developed the inspection software in about three days.
An experienced visualization researcher supplied the technical vision, connected the inspection tasks to existing techniques, and guided the implementation as the requirements became clearer.

\subsubsection{Documenting the Project in an AppCard}

We used the completed project to create both a traditional application paper and an \ac.
For the paper, a multi-agent system inspected the code repository, researched related work, analyzed the design and contributions, and wrote and reviewed the manuscript.
A visualization researcher helped decide which contributions to claim and later supplied screenshots and photographs.
For the \ac, we used Codex with 6.1 Sol High and gave it substantial guidance in drafting the Human-Focused Summary and the Agent-Ready Specification.
The supplementary material includes both the generated paper and the complete \ac.

The choice of projection illustrates how we documented the design.
The Human-Focused Summary explains why we chose a simple cylindrical projection after considering a distortion-minimizing parameterization.
The unrolled map preserves the coordinates inspectors use to report a finding (axial position and azimuth) and keeps the winding legible.
The Agent-Ready Specification translates that choice into requirements for a new implementation.
Each annotation is stored once in map coordinates and projected into the other views. Because unrolling distorts distances, lengths and areas are measured on the 3D mesh.
The specification records the map orientation, camera transforms, and measurement units, along with the processing stages, technology stack, and project layout.
It also describes how to check the map-to-mesh correspondence on a synthetic cylinder and verify that selecting a point on the map opens a photograph of the same location.

The summary also records the metrologists' response. After seeing the tool on scans of one assembly, they requested integration into their workflow and dedicated funding to further development.
The effect on inspection effort remains to be measured.
Open issues include scale calibration, a physical angular reference for comparing repeated scans, and agreement on domain acceptance criteria.

\subsubsection{Reproducing the Visual Inspection Tool}

We wanted to know how much of the metrologists' inspection workflow a coding agent could recover from the \ac and how much it could recover from the application paper.
A practical test was whether an inspector could use the resulting tool to trace a crack and count the winding turns it crossed.

\begin{table*}[t]
    \centering
    \caption{Both reproductions recovered the linked views. The \ac reproduction also preserved nearly all of the original inspection features, while the paper reproduction lacked winding separation, live crack-tracing previews, and high-resolution 3D streaming.}
    \label{tab:inspection-reproduction}
    \small
    \setlength{\tabcolsep}{4pt}
    \renewcommand{\arraystretch}{1.15}
    \begin{tabular}{@{}>{\raggedright\arraybackslash}p{0.17\textwidth}>{\raggedright\arraybackslash}p{0.32\textwidth}>{\raggedright\arraybackslash}p{0.24\textwidth}>{\raggedright\arraybackslash}p{0.21\textwidth}@{}}
        \hline
        \textbf{Capability} & \textbf{Original} & \textbf{\ac reproduction} & \textbf{Paper reproduction} \\
        \hline
        Create and edit annotations interactively & Draw on the map or photo and edit regions on the map. The 3D view supports picking and navigation. & Identical & Draw and edit in all three views, but error in projection in photo view \\
        Trace a crack & The magnetic path follows the cursor. Mix map and photo anchors, choose potting-edge or bright-hairline snapping, and trim finished endpoints. & Identical & Working without preview. \\
        Separate the two windings & Segmenting the two coils & Identical & Not working \\
        Level of detail streaming & Native-resolution 3D tile streaming, dataset switching, false color, edge display, and detailed 3D controls. & Preserves streaming, low/medium/high dataset switching, false color, and edge display. No viewport-based updates & Not working \\
        Measure, save findings, other settings & Surface and sheet measurements, named and recolorable findings, and explicit save/reload, image processing. & Nearly Identical & Only subset implemented \\
        \hline
    \end{tabular}
\end{table*}

We asked Astra~6 to reproduce the inspection tool twice using the same coil data and implementation prompt, once from the Agent-Ready Specification in the \ac and once from the application paper.
Each run proceeded without the original code or further human guidance.
When we tested the reproductions, both linked an unrolled map of the bore to a 3D cutaway and the source photographs (Figure~\ref{fig:inspection-comparison}).

The \ac reproduction recovered nearly all of the original inspection features (Table~\ref{tab:inspection-reproduction}).
We could trace a crack with a live preview, inspect fine surface detail as high-resolution 3D tiles loaded, and count the turns the crack crossed on each winding.
For the crack we tested, color-based segmentation recovered the original counts of ten and nine turns, with the winding labels reversed.
The paper reproduction offered a much simpler interface.
It traced cracks between clicks and lacked both the live preview and high-resolution 3D streaming.
Its segmentation detected copper but merged the two windings. The tool therefore could not report how many turns a crack crossed on each winding, the measurement the metrologist valued most.
The lines of code code reflected this difference in scope.
Compared with the original tool's 10,185 lines, the \ac reproduction contained 7,391 lines (72.6\%) and the paper reproduction 4,485 (44.0\%). While this is not a measure of reproduction accuracy, it confirms that overall less features were implemented by using the paper. 

This simple experiment was limited to one project because the only \ac available to us was the one we created for the inspection tool.
The comparison suggests that an \ac can convey enough detail for a coding agent to reproduce a feature that domain experts rely on, while this reproduction remains limited using an application paper.

%% file: discussion_conclusion.tex
\section{Discussion}
\label{sec:discussion}

Consider a doctoral student who works with a domain scientist to adapt an established visualization technique to a problem in the scientist's lab.
A second lab might put their \ac to use, yet the student may still need a conventional paper for the work to count toward graduation or a faculty application.
Asking the student to prepare a full manuscript as well as a card adds to the work of publication.
For this kind of application research, we propose that the \ac itself be eligible for peer review and publication.

The Journal of Open Source Software offers a precedent for giving research software a short, peer-reviewed, citable publication~\cite{smith_joss_2018}.
For \acs, the review criteria are still open. Which parts of the design rationale and specification would give reviewers enough evidence to recommend publication?
A venue could settle that question for its authors. How much weight an accepted card carries in a hiring or promotion decision is a judgment departments would have to make for themselves.

\begin{itemize}

\item \textbf{What belongs in a card?}
A domain scientist reading the Human-Focused Summary needs to know which design choices will still matter in a new setting.
In our inspection example, the unrolled map lets an inspector survey the entire bore, but the projection distorts distances.
The Agent-Ready Specification therefore requires lengths to be measured on the 3D mesh.
A team adapting the approach can change the projection and still understand why it needs to check the accuracy of measurements.

Even a small interaction detail may belong in the specification if it changes how an expert performs the task.
For example, only one of our two reproductions let the inspector see a crack trace follow the cursor before placing the next point (Table~\ref{tab:inspection-reproduction}).
How much detail a reviewer should expect will depend both on what the task demands and on what different agents can reliably infer.
An agent drafting a card can easily invent plausible reasons after the fact.

    \item \textbf{Is including code necessary or even limiting?}
We propose making code optional. When authors can share the version used in the project, reviewers can compare the original and rebuilt tools on the same data.
A discrepancy may expose a missing requirement. It may also reflect an implementation choice that another team can safely change.
When licenses or data restrictions prevent that comparison, what checks would give a reviewer confidence in the specification?
If the card evolves, which results from the archived implementation still support the claims in the revised card?

\item \textbf{How should we judge whether a card is useful?}
At publication, reviewers could assess how the authors identified the domain need, why they chose a design, and whether the proposed checks address the failures that matter to users. Evidence of scientific benefit may emerge much later. A scientist's account of a decision that changed after adopting the approach would support a claim about its value in practice. An account of an unsuccessful adaptation could be just as informative about where the approach applies.

A platform could help readers find these accounts alongside the versions they concern.
Download counts may include automated retrievals. A card used throughout a small specialist community, or inside a lab working with restricted data, may attract little public activity.
If committees begin rewarding downloads, a researcher who wants to serve one of those communities has a professional incentive to choose a more popular problem.

    \item \textbf{Who does the work and who gets credit?}
A domain partner may identify an assumption that makes a design valid. Years later, a team working with different data may discover where it breaks down and contribute a better check.
Who has the time and authority to review the correction once the original collaboration ends?

One possibility is to name contributors and describe their roles on each reviewed version.
A candidate for promotion could then point to the release they maintained, the correction they made, and an independent account of its use.
Whether a department or funding panel would give that work weight comparable to authorship of a paper remains an open question.
\item \textbf{How do we preserve lineage of scientific contributions?}
Suppose a team adapts an \ac, keeping a visual encoding introduced in a paper and a verification check that a domain partner added in a later version of the card. Citing the paper would acknowledge the encoding. Citing the specific release of the card would let readers find the check and its contributor, following a practice already recommended for software~\cite{smith_citation_2016}. How should a later team carry those references forward when it revises one of the two contributions?

    \item \textbf{How would a platform get started and stay healthy?}
A platform could start with authors who still have the data and code behind their published work. They could use AI to draft cards from the paper and its artifacts, check them, and share them.
This could quickly add past work to the platform, but cards drafted years later risk the invented reasoning discussed above, since the original rationale is often no longer recorded.
Researchers have little reason to search a collection until it contains work relevant to their problems. As the collection grows, the scarce resource may become reviewers' time. An existing host such as Hugging Face could support discovery, but a venue would still need to decide who reviews submissions and who preserves the versions it accepts.

\end{itemize}

\section{Limitations and Conclusion}
\label{sec:conclusion}
We propose \acs as a way to publish the reasoning that connects a scientific problem to a visualization design and to give another team the means to act on it.
In the inspection example, an agent working from the specification recovered the winding counts that mattered to the metrologist.
Our team wrote the card and assessed the reconstructions on the original data. Whether scientists outside that collaboration could discover the card and adapt the approach to a different problem remains open.
Likewise, our small citation sample records who cited selected award papers. Assessing their influence on scientific practice would require evidence from the scientists using the work.

Our proposal concerns applications built primarily from established techniques. A new algorithm still warrants technical review in its own right.
Exploratory tasks without crisp correctness checks will rely more on expert accounts than on executable checks.
Restricted data limit what can be released or checked, even when an Agent-Ready Specification is provided.
The format assumes access to capable coding agents, which today are mostly commercial and unevenly available across institutions.
As coding agents change, the level of detail a specification needs is likely to change with them.

A visualization venue could pilot \acs by accepting the Human-Focused Summary and Agent-Ready Specification together as a citable, peer-reviewed publication. Independent teams, including domain scientists, could try adapting an approach to a new problem using the card, a paper with its artifacts, or the domain request alone. Their accounts of where they needed expert help would tell us what the format leaves implicit. Authors and reviewers could also report the effort each submission required.

When a researcher lists a reviewed \ac on a CV, will a hiring or promotion committee recognize the work of identifying the domain problem, choosing a design, and helping others build on it?
We offer the two-part card as a starting point and invite the visualization community to try it in other domains.
Whether researchers can afford to publish this way will also depend on what their institutions choose to reward.